\documentclass[onecolumn,preprintnumbers,nofootinbib,amsmath,amssymb,aps,prd,11pt]{revtex4-2}

\usepackage{graphicx}
\usepackage{dcolumn}
\usepackage{bm}
\usepackage{hyperref}
\usepackage{slashed}
\usepackage{multirow}
\usepackage{booktabs}
\usepackage{soul}
\usepackage{slashed}
\DeclareUnicodeCharacter{2212}{\textendash}
\def\be{\begin{equation}}
\def\ee{\end{equation}}
\def\bea{\begin{eqnarray}}
\def\eea{\end{eqnarray}}

\providecommand{\pasp}{Publ.\ Astron.\ Soc.\ Pac.}

\newcolumntype{R}{>{\hsize=.55\hsize\raggedright\arraybackslash}X}  
\newcolumntype{S}{>{\hsize=.95\hsize\raggedright\arraybackslash}X}  
\newcolumntype{T}{>{\hsize=1.50\hsize\raggedright\arraybackslash}X} 

\def\beq{\begin{equation}}
\def\eeq{\end{equation}}

\usepackage{makecell}

\usepackage[normalem]{ulem}

\usepackage{xcolor}

\makeatletter
\newcommand{\Biggg}{\bBigg@{3.5}}
\makeatother

\begin{document}

\begin{flushright}
CERN-TH-2026-360\\
NORDITA 2026-117
\end{flushright}

\title{Coleman--Weinberg Dark Energy}

\author{Aleksandr Chatrchyan${}^{1}$}\email{aleksandr.chatrchyan@cern.ch}
\author{Florian Niedermann${}^2$}\email{florian.niedermann@su.se}
\author{Martin S.~Sloth${}^3$}\email{sloth@sdu.dk}
\affiliation{%
${}^1$ Theoretical Physics Department, CERN, 1211 Geneva 23, Switzerland \\
${}^2$ Nordita, KTH Royal Institute of Technology and Stockholm University\\
Hannes Alfv\'ens v\"ag 12, SE-106 91 Stockholm, Sweden\\
${}^3$ Universe-Origins, University of Southern Denmark, Campusvej 55, 5230 Odense M, Denmark}%

\begin{abstract}
We consider the modulus of a complex scalar field charged under a local $\mathrm{U}(1)$ as a quintessence candidate. In this simple model, evolving dark energy arises naturally at late times through radiative symmetry breaking. In addition, if the field is very weakly coupled to dark matter, it can also give rise to a sizeable yet transient energy contribution around matter–radiation equality, thereby providing a unified description of early and late dark energy with potential applications to both the Hubble tension and the DESI anomaly. An initial test against late-time cosmological datasets yields a fit improvement comparable to that obtained by varying the Taylor coefficients of the equation-of-state parameter.      
\end{abstract}

\maketitle

\tableofcontents

\section{Introduction}

It is difficult to decide whether the DESI anomaly \cite{DESI:2025zgx} or the Hubble tension \cite{DiValentino:2021izs} is the single most hotly debated current theme in cosmology. But they may in fact be two different manifestations of the same underlying problem, the shortcoming of the $\Lambda$CDM model.

The DESI anomaly manifests itself through weak evidence for late-time evolving dark energy within the $w_0w_a$ parametrization when DESI baryon acoustic oscillations (BAO) data are combined with cosmic microwave background (CMB) or Type Ia supernova (SN) data~\cite{DESI:2025zgx}. From a fundamental physics standpoint, dark energy may most easily be understood as a non-vanishing gravitating ground state energy of some quantum fields contributing to the vacuum energy of the universe. Within this interpretation, the evolution in dark energy is a reflection of a change in the microphysics underlying the ground state energy, a characteristic feature of cosmological phase transitions. Slowly evolving dark energy at late times may therefore indicate that our universe is currently undergoing a continuous, slow roll-over phase transition in the dark sector.

A simple and minimal description of such a cosmological phase transition is provided by a scalar field with a radiatively generated Coleman--Weinberg (CW) potential \cite{Coleman:1973jx}. Not only is the CW potential natural, it is in fact an unavoidable part of the self-consistent quantum field theory treatment of a self-interacting charged scalar field when taking loop corrections into account. In particular, gauge loops necessarily contribute to the effective potential and can drive radiative symmetry breaking when its quartic self-coupling is sufficiently small. This is also the reason that CW potentials were originally studied as a possible origin of both the electroweak phase transition~\cite{Weinberg:1976pe,Witten:1980ez} and inflation~\cite{Linde:1981mu,Albrecht:1982wi}. In this paper, we are studying a scalar field with a CW potential as the origin of late-time evolving dark energy.

In addition to the DESI anomaly and the weak evidence for late-time evolving dark energy, another current grand theme of cosmology is the Hubble tension. Measurements of the local expansion rate using Type Ia SNe~\cite{Breuval:2024lsv} or Type II SNe~\cite{Vogl:2024bum}, or time-delay gravitational lensing~\cite{TDCOSMO:2026dxn}, favor a significantly higher expansion rate, $H_0$, than predicted by $\Lambda$CDM when fitted to CMB data~\cite{Planck:2018vyg} (for a review see~\cite{CosmoVerseNetwork:2025alb}).

In order to resolve the Hubble tension with new physics beyond $\Lambda$CDM, one of the crucial conditions that has to be satisfied is the relation $r_d\cdot H_0$ between the sound horizon at baryon drag $r_d$ and the expansion rate. This product is measured to high precision by DESI, assuming flat
$\Lambda$CDM: $r_d\cdot H_0= 101.54 \pm 0.73$ (100 km)/s \cite{DESI:2025zgx}. This means that any resolution to the Hubble tension in terms of new physics, which leads to a higher value of $H_0$, must also lower the sound horizon $r_d$ to the extent that this product remains fixed within the new model~\cite{Knox:2019rjx}. Since the sound-horizon only depends on the energy and matter contents before recombination, it implies the need for a new matter or energy component before recombination (or modifications of the physics of recombination). Obviously, late-time evolving dark energy will not do the job alone, and naively, another solution is needed for the Hubble tension.

Many models have been proposed as late-time evolving dark energy models that can apparently solve the DESI anomaly, e.g.~\cite{Khoury:2025txd,Kou:2025yfr,Chen:2025ywv,Liu:2025bss,Wang:2025znm,Caldwell:2025inn,SanchezLopez:2025uzw,Bedroya:2025fwh}. However, these models suffer exactly the shortcoming that they leave the Hubble tension unresolved. On the other hand, several models have been proposed that address the Hubble tension, most prominently, the Axion Early Dark Energy (axiEDE) model~\cite{Poulin:2018cxd} and the New Early Dark Energy (NEDE) models \cite{Niedermann:2019olb,Niedermann:2020dwg,Niedermann:2021vgd,Niedermann:2021ijp,Garny:2024ums,Garny:2025kqj}. It turns out that these models can also ameliorate the DESI anomaly \cite{Garny:2025szk,Garny:2026ish,Garny:2026gcs,Schoneberg:2026buf}. At this point one might be discouraged from pursuing evolving dark energy altogether as an explanation of the DESI anomaly. Instead, we advocate for the following principle: If late-time evolving dark energy should be taken seriously as a solution to the DESI anomaly, it must also hold in itself an alternative way of addressing the Hubble tension. 

Part of the success of the $w_0w_a$ parametrization in improving the fit to DESI data over $\Lambda$CDM when combined also with CMB is the implied phantom crossing. A phantom crossing within single-field quintessence is unphysical, but it has been shown that the same effect can be mimicked in a physically healthy model by coupling the quintessence field to dark matter (see~\cite{Das:2005yj} and later work in~\cite{Khoury:2025txd,Chen:2025ywv,Wang:2025znm,Bedroya:2025fwh}). We therefore allow for a coupling of the CW quintessence field to dark matter, with a surprising, but also very encouraging outcome. 

We find that coupling the CW quintessence field to dark matter provides a mechanism leading to a transient energy contribution around or before equality, which shares the characteristics of an early dark energy component, and can thus potentially also resolve the Hubble tension (closely related mechanisms were also explored in~\cite{Pitrou:2023swx,Uzan:2023dsk,SevillanoMunoz:2026jgk,Khoury:2026svx}). To be specific, the coupling to dark matter provides an additional contribution to the potential. The initial displacement in the dark-matter-induced potential therefore provides an early contribution to the dark sector energy budget, which decays quickly, quicker than radiation, when the CW field starts oscillating around equality in the time-dependent potential induced by dark matter. When the potential has faded away due to the redshifting of the dark matter energy density, the CW field is automatically located near the hilltop of the CW-potential. Finally, as the CW field slowly rolls towards the minimum of the CW potential, it behaves as a quintessence field, leading to late-time evolving dark energy, coupled to dark matter.

As we will demonstrate in this paper in detail, the result of coupling the CW field to dark matter is therefore a model that unifies a transient early energy component, similar to early dark energy and with the potential to resolve the Hubble tension, with a component of late-time evolving dark energy, which may resolve the DESI anomaly. This provides an interesting alternative to the models that solve both tensions by only modifying physics before recombination (such as hot NEDE with dark radiation matter decoupling (DRMD) \cite{Garny:2025kqj,Garny:2025szk,Garny:2026ish,Garny:2026gcs}), and offers a philosophically different route to a new tension-less model of cosmology beyond $\Lambda$CDM. We will refer to this new model as the Coleman--Weinberg Dark Energy (CWDE) model.

The outline of the paper is as follows. In the next section, we introduce the CWDE model and discuss how its dynamics leads to both a component of early dark energy and late-time quintessence.  In the subsequent phenomenology section we discuss an initial fit of the model to BAO and SN data. In particular, we find that CWDE does about as well in describing the data as the general $w_0w_a$ parametrization of late-time evolving dark energy. 
Finally, we conclude with a discussion of our results and an outlook on how to further test the CWDE model and experimentally discriminate this class of bi-epoch dark energy (BiDE) models from the class of early-time-only solutions (ETOS) mentioned above.

\section{The model}

We consider a dark sector featuring a local $U(1)$ gauge symmetry with gauge coupling $g$ and a complex scalar field $\Phi$, which will play the role of the quintessence and early dark energy field.\footnote{For a different ``gauged quintessence'' scenario with an inverse power-law potential see~\cite{Kaneta:2022kjj}.} The full dark-sector Lagrangian is given by
\begin{align}\label{eq:Lagrangian}
\mathcal{L}
=-|D\Phi|^2
-V_{\rm cl}(|\Phi|^2)
-\frac{1}{4}F_{\mu\nu}F^{\mu\nu}
+ \mathcal{L}_\mathrm{DM}[\Phi]\,.
\end{align}
Here, $D_\mu$ denotes the gauge-covariant derivative, $D_\mu\Phi=\partial_\mu\Phi-igA_\mu\Phi$,
and $F_{\mu\nu}$ is the field-strength tensor associated with a dark sector gauge field $A_\mu$. The final term describes an interaction between dark matter and the quintessence field $\Phi$, whose strength is controlled by the dimensionless coupling $y$. We discuss both a fermionic and bosonic dark matter particle, $\chi$, with Lagrangian
\begin{align}\label{eq:Lag_DM}
\mathcal{L}_\mathrm{DM} = \begin{cases}
-\bar{\chi}\left(i{\gamma^\mu\partial_\mu}+m_\chi\right)\chi-\frac{y}{M_{\rm Pl}}|\Phi|^2\bar{\chi}\chi\,, \quad \text{(F)}\\
-\frac{1}{2}\partial_\mu \chi\, \partial^\mu \chi - \frac{1}{2}m_\chi^2 \chi^2 - y |\Phi|^2 \chi^2 \,,\quad \text{(B)}
\end{cases}
\end{align}
The above action is invariant under $U(1)$ gauge transformations, with $\chi$ assumed to be a gauge singlet. In both cases $y$ is dimensionless, and is taken to be positive. (F) involves a Dirac fermion $\chi$ which is coupled through a dimension-five operator suppressed by $M_{\rm Pl}$; in contrast, (B) features a real scalar as dark matter, which is coupled through a renormalizable interaction.
Finally, the scalar's tree-level potential is given by %
\begin{align}
\label{eq:vac_pot} 
V_{\rm cl}(|\Phi|^2) = -\mu^2 |\Phi|^2+\lambda |\Phi|^4 + \tilde V_0\,, 
\end{align} 
where $\mu$ is the tree-level mass parameter and $\lambda$ denotes the scalar self-coupling.

\subsection{Effective potential}

Introducing the modulus $\phi \equiv \sqrt{2}|\Phi|\,$, the one-loop effective potential for the quintessence field can be expressed as
\begin{align}
    V_{\rm eff}(\phi)
    &=
    -\frac{\mu_{\rm eff}^2}{2}\phi^2
    \left(
        1-\frac{\phi^2}{2v^2}
    \right)
    +B\phi^4
    \left(
        \ln\frac{\phi^2}{v^2}
        -\frac{1}{2}
    \right)
    +\frac{v^2}{2}\left(\frac{\mu_\mathrm{eff}^2}{2}+B v^2\right) +\mathcal{O}(\phi^6),
    \label{eq:Veff_deformed_CW}
\end{align}
where $B= \tfrac{3g^4}{64\pi^2}$. Here, $v$ denotes the vacuum expectation value, defined by
$\left.dV_{\rm eff}/d\phi\right|_{\phi=v}=0$, and $\tilde V_0$ has been chosen such that $V_{\rm eff}(v)=0$. Moreover, we assumed that the field-dependent contribution to the dark matter mass remains a small correction, which is justified throughout the late-time cosmological evolution. More details on the derivation, including the dark-matter correction and the relation between the effective and tree-level parameters, are presented in Appendix~\ref{app:one_loop_potential}. In particular, we find 
\begin{align}\label{eq:loop}
    \mu_{\rm eff}^2
    &= \mu^2 +
    \begin{cases}
    +
    \frac{y m_\chi^3}{4\pi^2M_{\rm Pl}}
    \left(
        \ln\frac{m_\chi^2}{Q^2}-1
    \right)\,, \quad \text{(F)}\\
    -\frac{y m_\chi^2}{16\pi^2}
    \left(
        \ln\frac{m_\chi^2}{Q^2}-1
    \right), \quad \text{(B)}
    \end{cases}
\end{align}
where $Q$ is the renormalization scale. Since $\Phi$ is the quintessence field, we choose its mass parameter to be at most $\mu_{\rm eff}\sim H_0$. Protecting this ultralight scale against radiative corrections is one of the main model-building challenges when coupling dark
matter and dark energy~\cite{Garny:2006wc}. As a necessary condition, from \eqref{eq:loop}, we thus infer the upper bounds
\begin{align}\label{eq:bounds_y}
|y| \lesssim 
\begin{cases}
\frac{4\pi^2\,H_0^2 M_\mathrm{Pl}}{m_\chi^3}\quad \text{(F)}\, ,\\
\frac{16\pi^2\,H_0^2}{m_\chi^2}\quad \text{(B)}\,.
\end{cases}
\end{align}
Here, we arrive at a distinctive difference between fermionic and bosonic dark matter. For an ordinary fermion constituting all of dark matter,
phase-space constraints require a mass of at least approximately the
$\mathrm{keV}$ scale~\cite{Tremaine:1979we,Alvey:2020xsk}, leading to the very stringent condition
$|y|\lesssim 2\times  10^{-46} \left({\rm keV}/{m_\chi}\right)^3$. Bosonic dark matter, on the other hand, is not subject to the
Tremaine--Gunn bound and can be much lighter. Taking the
scale $m_\chi\sim10^{-20}\,\mathrm{eV}$ obtained from Ly$\alpha$ constraints~\cite{Rogers:2020ltq} as a reference gives the weaker (yet still strong) condition $|y|\lesssim 3\times10^{-24}\left({10^{-20}\,{\rm eV}}/{m_\chi}\right)^2$. Later we will find that these considerations favor bosonic dark matter when the CWDE model is required to provide an early-universe energy injection. We also note that the bound on $y$ ensures that the quadratic term is radiatively stable against dark-matter corrections, while its sensitivity to heavier dark sector particles (if they exist) depends on the ultraviolet completion.\footnote{In the CW regime, the renormalized quartic at the symmetry-breaking scale is of order $g^4/(16\pi^2)$ and thus vanishes with $g$. For $\mu=0$, the low-energy action therefore acquires a constant shift symmetry $\Phi\to\Phi+c$ in the limit $g,y\to0$. If the UV completion respects this symmetry in the same limit, field-dependent corrections to the potential must involve small symmetry-breaking parameters (see a related discussion in Secs.~III and IV of Ref.~\cite{Allison:2014zya}). Here, we assume that these $g$ and $y$ suppressed corrections from heavy states preserve the flatness of the CW hilltop.  Ultimately, their size depends on how these states couple to $\Phi$. We leave a detailed study of such UV completions to future work.}

In the bosonic case, the stability argument can be made more explicit by considering a vanishing tree-level mass, i.e.\ $\mu=0$. In that case a small quintessence mass with $|\delta\mu^2|\sim |y|m_\chi^2/(16\pi^2) \lesssim H_0^2$ is generated radiatively through the portal coupling at one-loop level. The hierarchy between the dark matter and quintessence mass scales can thus be maintained without fine-tuned cancellations provided $y$ satisfies the above bound. We further note that this one-loop correction is proportional to $m_\chi^2$, which is related to the fact that for $\mu  = 0$ the classical dark-sector matter Lagrangian becomes scale invariant in the limit $m_\chi\to0$.\footnote{To be specific, in this limit the action becomes invariant under the
global dilatation
\begin{align} \nonumber
    x'^\mu &= s x^\mu \,, \qquad
    \Phi'(x') = s^{-1}\Phi(x) \,, \qquad
    \chi'(x') = s^{-1}\chi(x) \,, \qquad
    A'_\mu(x') = s^{-1}A_\mu(x) \,.
\end{align}
\vspace{1.cm}} Small explicit mass parameters are therefore consistent with a softly broken classical scale-invariance in the dark sector.

\subsection{Dynamics}
The interaction term in Eq.~\eqref{eq:Lag_DM} promotes the effective dark matter mass to a $\phi$-dependent quantity
\begin{subequations}
\begin{align}
M_\chi(\phi) &= m_\chi + \frac{1}{2}\frac{y}{M_{\rm Pl}}\phi^2 \,, \quad &\text{(F)}\\
M_\chi^2(\phi) &= m_\chi^2 + y\,\phi^2 \,. \quad &\text{(B)}
\end{align}
\end{subequations}

For fermionic dark matter, we assume that $\chi$ has become nonrelativistic and that number-changing interactions are negligible by the times of interest. Our analysis does not depend on the specific production mechanism, provided these conditions are satisfied; gravitational freeze-in could be a minimal possible realization~\cite{Garny:2015sjg}.  

For bosonic dark matter, we instead consider a coherently oscillating scalar field produced through the misalignment mechanism. Provided $M_\chi\gg H$ and $|\dot M_\chi|\ll M_\chi^2$, the scalar oscillations admit an adiabatic description with a conserved comoving effective particle number. In both cases, the dark matter energy density can therefore be written as $\rho_\chi(\phi)\simeq M_\chi(\phi)n_\chi$, with $n_\chi\propto a^{-3}$. In the fermionic case, $n_\chi\simeq\langle\bar\chi\chi\rangle$ is the total particle number density, where the brackets denote a statistical average. In the bosonic case, $n_\chi=M_\chi\langle\chi^2\rangle$ is an effective number density, where the brackets denote an average over many oscillations on a timescale short compared with the cosmological evolution. Moreover, in the bosonic case, we assume that the dark sector is cold.

The total energy budget of the universe can then be expressed as $\rho_{\rm tot} = 3M_{\rm Pl}^2H_0^2 E^2(z)$, where $E(z) = H(z)/H_0$. The Friedmann equation in the spatially flat case reads
\begin{equation}
E^2(z) = \underbrace{\Omega_r(1+z)^4}_{\rm radiation}
+ \underbrace{\Omega_b(1+z)^3}_{\rm baryons}
+ \underbrace{  \frac{n_{\chi,0}\,M_\chi(\phi)}{3M_{\rm Pl}^2H_0^2}(1+z)^3   }_{\chi\text{ dark matter}}
+ \underbrace{\frac{\tfrac12\dot\phi^2+V_\mathrm{eff}(\phi)}{3M_{\rm Pl}^2H_0^2}}_{\phi\text{ field} }\,.
\label{eq:Efull}
\end{equation}
Here the first and second terms denote the relativistic and baryonic contributions, respectively, while the last two terms capture the dark matter and quintessence contributions. The matter density today can then be identified as (assuming for simplicity neutrinos are relativistic today)
\begin{align}
\Omega_m = \Omega_b + \frac{n_{\chi,0}\,M_\chi(\phi_0)}{3M_{\rm Pl}^2H_0^2}\,.
\label{eq_define_Omegam}
\end{align}
The dark matter contribution is normalized using its present-day physical mass $M_\chi(\phi_0)$, following the convention used in interacting quintessence models~\cite{Das:2005yj}. We can then define the residual energy component that we refer to as \textit{Coleman–Weinberg dark energy} through
\begin{align}\label{eq:Omega_CWDE}
\Omega_\mathrm{CWDE}(z) =  \frac{\tfrac12\dot\phi^2+V_\mathrm{eff}(\phi)}{3M_{\rm Pl}^2H_0^2} + \frac{n_{\chi,0}\,\left[M_\chi(\phi)-M_\chi(\phi_0)\right]}{3M_{\rm Pl}^2H_0^2}\,(1+z)^3 \,.
\end{align}
The first term is the energy of the quintessence field in a CW potential and the second term arises from the time-dependent part of its dark matter coupling. This in turn allows us to write the energy budget in Eq.~\eqref{eq:Efull} in the more conventional form
\begin{equation}
E^2(z) = \Omega_r(1+z)^4
+ \Omega_m(1+z)^3
+ \Omega_\mathrm{CWDE}(z)\,,
\label{eq:Efull2}
\end{equation}
where $\Omega_\mathrm{CWDE}(0) = (1-\Omega_m-\Omega_r)$.
In particular, as we will argue later in Sec.~\ref{sec:early} and Sec.~\ref{sec:late}, $\Omega_\mathrm{CWDE}(z)$ gives rise to both an early universe energy injection (akin to early dark energy) and late-time evolving dark energy.

The background evolution of $\phi$ is governed by
\begin{equation}
\ddot \phi + 3H\dot\phi + V_\mathrm{eff}'(\phi) + M_{\chi}'(\phi)n_{\chi} = 0\,,
\label{eq:eom}
\end{equation}
where the last term describes the force induced by the dark matter coupling, with $M_{\chi}'(\phi)=y\phi/M_{\rm Pl}$ for (F) and $M_{\chi}'(\phi)=y\phi/M_\chi(\phi)$ for (B).
This force is derived from the density-dependent potential $n_\chi M_\chi(\phi)$. Its field-dependent part is quadratic in $\phi$ in the fermionic scenario.\footnote{We note that a similar density-induced mass term at a CW hilltop arises in the context of fifth-force screening~\cite{Burrage:2016xzz}.} In the bosonic case, it is approximately quadratic for $\phi^2\ll m_\chi^2/y$, where $M_\chi(\phi)\simeq m_\chi$, but becomes approximately linear for $\phi^2\gg m_\chi^2/y$, with slope $\sqrt{y}\,n_\chi$. This linear behavior can be understood microscopically from the adjustment of the dark matter oscillation amplitude. In the adiabatic regime, the conserved comoving number implies $\langle\chi^2\rangle=n_\chi/M_\chi(\phi)$. Thus, although the microscopic interaction is quadratic in $\phi$, the decrease of the oscillation amplitude with increasing $M_\chi(\phi)$ makes the averaged force approximately independent of $\phi$ at large field values, $y\phi \langle \chi^2 \rangle = y\,\phi\, n_\chi/M_\chi(\phi) \to \sqrt{y}\,n_\chi$, corresponding to an effectively linear potential.

\subsubsection{Early-time energy injection}\label{sec:early}

Deep in radiation domination, $H(a)\propto a^{-2}$. We assume that the field is overdamped, with Hubble friction dominating its response to both the dark-matter-induced force and the contribution arising from the CW potential. The field therefore remains approximately frozen at a value $\phi_i$, as in the usual misalignment scenario. During this period, $M_\chi(\phi)\simeq M_\chi(\phi_i)$ is approximately constant, and the dark matter density scales as $a^{-3}$.

To estimate the onset of oscillations, we introduce the density-dependent potential
\begin{equation}
U(\phi,a)\equiv V_{\rm eff}(\phi)+n_\chi(a)M_\chi(\phi) \simeq n_\chi(a)M_\chi(\phi)\,,
\end{equation}
where we have checked that in the parameter range of interest for this work, the CW contribution can be neglected at early times. The field begins to evolve appreciably when $H(a)$ becomes comparable to the characteristic scale,
\begin{equation}
H_{\rm osc}^2(a)\simeq
\left|
\frac{\partial U(\phi,a)/\partial\phi}{\phi}
\right|_{\phi=\phi_i}.
\label{eq:onset_of_oscillations}
\end{equation}
This provides an order-of-magnitude estimate of the onset of oscillations about the origin when the dark-matter-induced force dominates~\cite{Turner:1983he}.
It scales as
\begin{subequations}
\label{eq:Hos}
\begin{align}
\text{(F)}\qquad
H_{\rm osc}^2(a)
&\simeq \frac{y}{M_{\rm Pl}}n_\chi(a),
\label{eq:HosF}
\\
\text{(B)}\qquad
H_{\rm osc}^2(a)
&\simeq \frac{y}{M_\chi(\phi_i)}n_\chi(a).
\label{eq:HosB}
\end{align}
\end{subequations}
While $\phi$ remains frozen, both expressions scale as $a^{-3}$. Consequently, $H_{\rm osc}^2/H^2\propto a$ during radiation domination, allowing the initially overdamped field to begin oscillating as the universe expands.

If $H$ remains larger than $H_{\rm osc}$ until the matter era, it will remain so also later, since both quantities scale as $a^{-3/2}$ in the matter era. Eventually, the CW term will take over, leading to a quintessence-type dynamics for $\phi$ with a slowly-increasing dark matter mass.\footnote{For related two-field dynamics in the context of axion models see~\cite{DAmico:2016jbm,Smith:2024ibv,deSouza:2026qyf}.}

An alternative possibility, which is at the core of this work, is when $H$ drops below $H_{\rm osc}$ in the radiation era. At this stage the $\phi$ field starts oscillating around the minimum of the $\chi$-induced potential at\footnote{As a technical aside, when discussing oscillations through the origin, we use $\phi$ as a variable along a fixed direction in complex field space, so that $\Phi=\phi/\sqrt{2}$ in a suitable gauge. The potential and dark matter mass depend only on $\phi^2$, and the background equations extend smoothly to either sign.} $\phi=0$. These oscillations lead to a periodically-modulated decreasing mass for the $\chi$ field. 
Neglecting the CW contribution, the dark-matter-induced potential is \textit{exactly} quadratic in the fermionic case and \textit{approximately} quadratic for $y\phi^2\ll m_\chi^2$ in the bosonic case. In this regime, the effective scalar mass can be identified as 
\begin{align}\label{eq:m_phi}
m_\phi(a)\simeq H_{\rm osc}(a)\,.
\end{align}
Due to Eq.~\eqref{eq:Hos}, it scales as $a^{-3/2}$. Consequently, during radiation domination, $m_\phi/H\propto a^{1/2}$, compared with $m_\phi/H\propto a^2$ for a constant scalar mass. The transition from overdamped evolution to rapid oscillations is therefore more gradual in our scenario. Later during matter domination  $m_\phi/H\simeq \mathrm{const}$, and thus the number of oscillations per Hubble time remains approximately constant. 

When $m_\phi\gg H$, the mass varies adiabatically over an oscillation period, and the comoving effective particle number is approximately conserved:
\begin{equation}
n_\phi a^3
=\frac{1}{2}m_\phi\,\bar{\phi}^2a^3
\simeq \mathrm{const}
\qquad\Longrightarrow\qquad
\bar{\phi}\propto a^{-3/2}m_\phi^{-1/2}
\propto a^{-3/4},
\end{equation}
where $\bar{\phi}$ denotes the oscillation amplitude. The same $a^{-3/4}$ scaling was derived in the context of symmetron-screening in~\cite{Hinterbichler:2011ca}. The oscillation-averaged density-dependent potential energy therefore scales as
\begin{equation}
\left\langle n_\chi[M_\chi(\phi)-m_\chi]\right\rangle
=\frac{1}{2}m_\phi^2\langle\phi^2\rangle
\propto a^{-9/2}.
\end{equation}
The averaged kinetic energy is equal to this contribution in the adiabatic regime. Their sum thus also redshifts as $a^{-9/2}$, corresponding to an averaged equation of state $w=1/2$ for this combined component. It dilutes faster than radiation and consequently becomes a progressively smaller fraction of the total energy density. Ref.~\cite{Pitrou:2023swx} also found faster-than-radiation dilution of the scalar energy density in a model with dark matter coupling. More generally, an early transient component sourced by a field-dependent dark matter mass has been studied analytically in Ref.~\cite{SevillanoMunoz:2026jgk}. A concrete axion realization was confronted with cosmological data in Ref.~\cite{Khoury:2026svx}, where the transient component near equality was found to be too small in the preferred parameter region to resolve the Hubble tension.

To quantify this new transient contribution, we define the fractional energy density in the oscillating component as
\begin{align}
\label{eq:ede_fraction_definition}
f(z)
&\equiv
\frac{\tfrac12\dot\phi^2
+n_{\chi,0}\left[M_\chi(\phi)-m_\chi\right] (1+z)^3}
{3M_{\rm Pl}^2H^2(z)}
\simeq \frac{\Omega_{\rm CWDE}(z)}{E^2(z)}.
\end{align}
The last approximation applies when the vacuum potential $V_{\rm eff}(\phi)$ and the present-day mass correction $n_\chi(z)[M_\chi(\phi_0)-m_\chi]$ are both negligible compared with the energy density in the oscillating component. It is normalized such that $f(z) = 0$ if $\phi=\dot\phi=0$.

\begin{figure}
    \centering
    \includegraphics[width=0.99\linewidth]{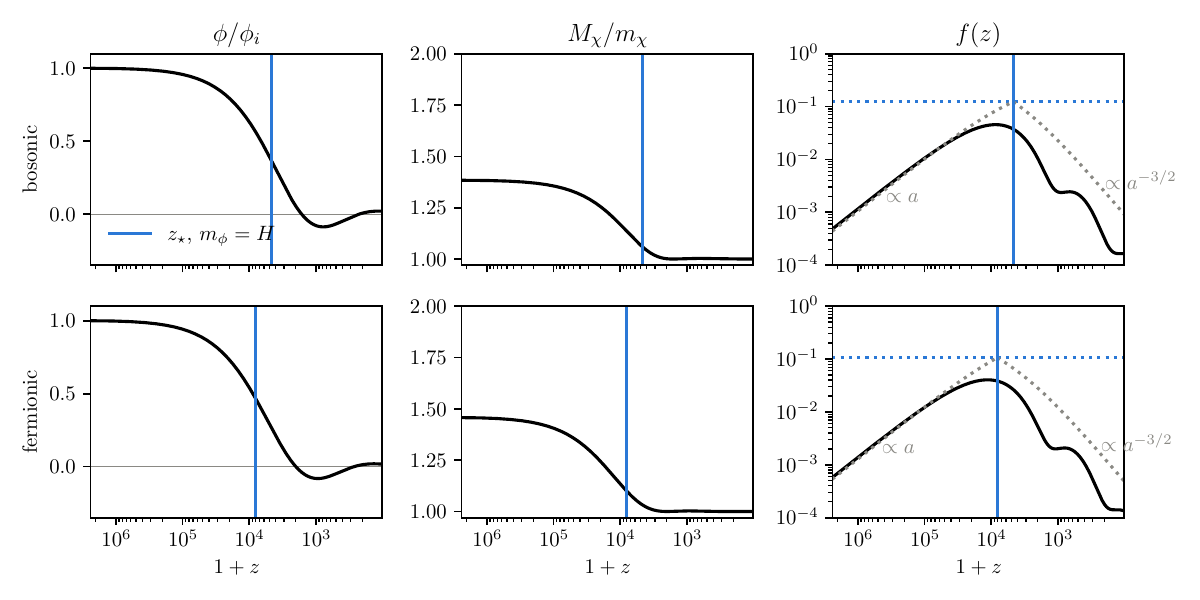}
    \caption{Early-time evolution for bosonic (top) and fermionic (bottom) dark matter scenarios for a standard background cosmology. From left to right: the field (normalized to its initial value), the dark matter mass in units of the bare mass, and the transient energy fraction, also known as early dark energy, defined in \eqref{eq:ede_fraction_definition}. The figures are obtained by integrating Eqs.~(\ref{eq:eom}) and~(\ref{eq:Efull}) from deep in the radiation era with the field initially frozen. The blue lines show the analytical estimates in \eqref{eq_fz_fermions} and \eqref{eq_fz_bosons} for $z_{\star}$ and $f_{\star}$, while the gray dotted lines show the $a^{-3+4}=a$ and $a^{-9/2+3}=a^{-3/2}$ scalings, which lead to a transient energy injection akin to early dark energy models.}
    \label{fig:early_dynamics}
\end{figure}

To illustrate these features, Fig.~\ref{fig:early_dynamics} shows the early-time evolution of the scalar field, the dark matter mass, and the associated transient energy component for fermionic (bottom) and bosonic (top) dark matter. We choose $\kappa_0=0.7$ and $\varphi_i=0.8$, where
\begin{equation}\label{eq:def_mu0}
\varphi\equiv\frac{\phi}{M_{\rm Pl}}\,,
\qquad
\kappa_0\equiv\frac{m_\chi^{1/p}}{yM_{\rm Pl}^{1/p}}\,,
\end{equation}
with $p=1$ for fermionic and $p=1/2$ for bosonic dark matter. The field-dependent dark matter mass then takes the unified form
\begin{equation}
M_\chi(\varphi)
=m_\chi\left(1+\frac{\varphi^2}{2p\kappa_0}\right)^p \,.
\end{equation}
We adopt the benchmark values $\Omega_b=0.050$, $h=0.7$, $\Omega_r = 8.5 \times 10^{-5}$, and $\Omega_{\rm cdm}=0.260$, where 
\begin{equation}\label{eq:Omega_cdm}
\Omega_{\rm cdm}
=\frac{n_{\chi,0}m_\chi}{3M_{\rm Pl}^2H_0^2}
\end{equation}
denotes the contribution from the field-independent mass.  
These values give a redshift at matter--radiation equality  of $1+z_{\rm eq}\simeq3.6\times10^3$, excluding the transient component. The curves are obtained by solving the Klein-Gordon equation~\eqref{eq:eom} together with the Friedmann equation~\eqref{eq:Efull} self-consistently, retaining the CW contribution in (\ref{eq:ede_fraction_definition}) and imposing the initial conditions $\varphi=\varphi_i$ and $\dot\varphi=0$ deep in radiation domination. The gray dotted lines indicate the analytic scalings derived above, which agree well with the numerical evolution in their respective regimes of validity. For these benchmark parameters, the fermionic and bosonic scenarios exhibit similar dynamics. In particular, we see that $f(a)$ peaks before matter-radiation equality leading to a localized ``energy injection''. This is similar to early dark energy models, although there, the initial rise is more pronounced with~\cite{Poulin:2018cxd,Niedermann:2019olb} $f(a) \propto a^4$ (rather than $f(a) \propto a$ here).

We denote the moment when $H=H_{\rm osc}$ by $z_\star$ and the fractional energy density at that time by $f_\star=f(z_\star)$. Below we estimate these quantities in terms of $\varphi_i$ and $\kappa_0$. For simplicity, we neglect both the CW potential and the scalar kinetic energy and approximate $\varphi(z_\star)\simeq\varphi_i$. We split the remaining dark-sector energy density into a cold dark matter component $\Omega_\mathrm{cdm}$ as defined in \eqref{eq:Omega_cdm}, which scales as $a^{-3}$, and an additional transient contribution,
\begin{equation}
\frac{\Delta H^2}{H_0^2}
=\frac{n_{\chi,0}[M_\chi(\phi)-m_\chi]}{3M_{\rm Pl}^2H_0^2}(1+z)^3.
\end{equation}
Comparing this with Eq.~\eqref{eq:Omega_CWDE}, we can relate it to the CWDE component via $\Omega_{\rm CWDE}(z)\simeq \Delta H^2 /H_0^2$, which assumes $(M_\chi(\phi_0)-m_\chi)/m_\chi \ll1$ as well as a negligible vacuum contribution.
We can therefore identify $f_\star\simeq\Omega_{\rm CWDE}(z_\star)/E^2(z_\star)$, where $z_\star$ is determined by $H(z_\star)=H_{\rm osc}(z_\star)$.

In the fermionic scenario, Eq.~\eqref{eq:HosF} gives
\begin{equation}
\frac{H_{\rm osc}^2(z)}{H_0^2}
=\frac{3\Omega_{\rm cdm}}{\kappa_0}(1+z)^3.
\end{equation}
Inserting this into the two conditions above yields
\begin{equation}
f_\star\simeq\frac{\varphi_i^2}{6},
\qquad
1+z_\star\simeq
\frac{\Omega_{\rm cdm}
\left(\frac{3}{\kappa_0}-1-\frac{\varphi_i^2}{2\kappa_0}\right)-\Omega_b}
{\Omega_r}.
\label{eq_fz_fermions}
\end{equation}

In the bosonic scenario, Eq.~\eqref{eq:HosB} instead gives
\begin{equation}
\frac{H_{\rm osc}^2(z)}{H_0^2}
\simeq
\frac{3\Omega_{\rm cdm}(1+z)^3}
{\kappa_0\sqrt{1+\varphi_i^2/\kappa_0}},
\end{equation}
leading to
\begin{align}
f_\star
&\simeq\frac{\kappa_0}{3}
\left(1+{\varphi_i^2}/{\kappa_0}
-\sqrt{1+{\varphi_i^2}/{\kappa_0}}\right)\,,
&1+z_\star
\simeq
\frac{\Omega_{\rm cdm}
\left(\frac{3}{\kappa_0\sqrt{1+\varphi_i^2/\kappa_0}}
-\sqrt{1+{\varphi_i^2}/{\kappa_0}}\right)-\Omega_b}
{\Omega_r}\,.
\label{eq_fz_bosons}
\end{align}
For $\varphi_i^2\ll\kappa_0$, equivalent to $\phi_i^2\ll m_\chi^2/y$ in the bosonic case, both scenarios give $f_\star\simeq\varphi_i^2/6$ and $z_\star \,\Omega_r \simeq \Omega_\mathrm{cdm} \left( 3/\kappa_0 -1\right) - \Omega_b$. These estimates of the oscillation onset apply when the expression for $1+z_\star$ is positive.

In Fig.~\ref{fig:early_dynamics}, the solid blue vertical line indicates the estimated $z_\star$, while the horizontal dotted blue line marks the estimated $f_\star$. For the examples shown, the estimate of $f_\star$ exceeds the numerical value by a factor of approximately $2$--$3$. This discrepancy reflects the fact that the field has already begun to roll and acquire kinetic energy by the estimated onset.

\begin{figure}
    \centering
    \includegraphics[width=0.49\linewidth]{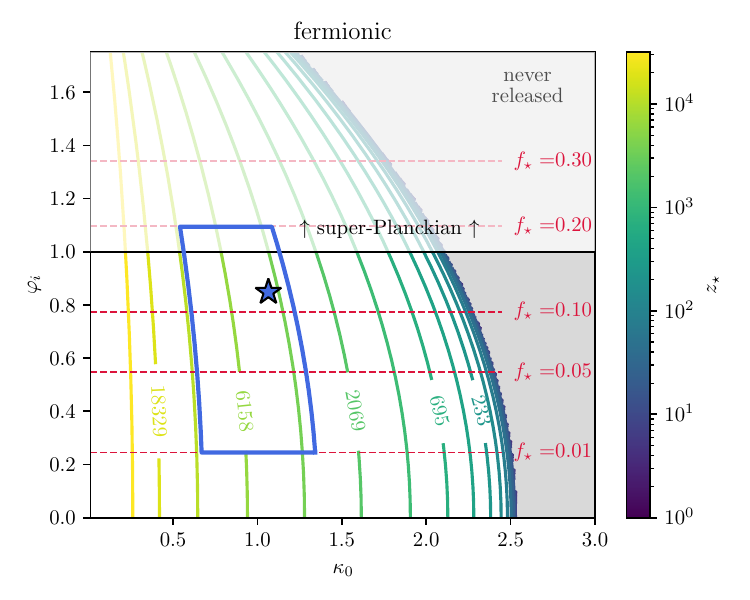}
    \includegraphics[width=0.49\linewidth]{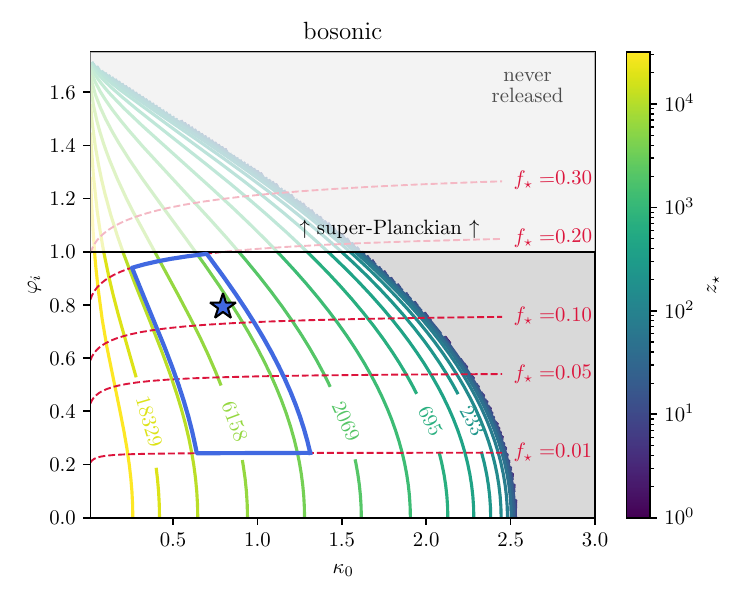}
    \caption{Mapping between the model parameters $(\kappa_0,\varphi_i)$ and the phenomenological parameters $(f_\star,z_\star)$, which characterize the fractional energy density and redshift of the pre-recombination energy injection into the dark sector. For both fermionic (left) and bosonic (right) dark matter, the quintessence model can produce a contribution in the range $0.01 < f_\star < 0.2$ for near-Planckian initial field values. The blue contour marks the approximate region in $(f_\star,z_\star)$ used for the parameter scan in Sec.~\ref{sec:pheno}. At the same time, it is the region that is broadly relevant to an early dark energy resolution of the Hubble tension. The blue stars correspond to the parameter choice in the reduced runs in Sec.~\ref{sec:pheno}.}
    \label{fig:fz_from_phim0}
\end{figure}

A transient energy contribution around matter--radiation equality can reduce the sound horizon and thereby potentially resolve the Hubble tension, allowing a larger inferred $H_0$ while approximately preserving the CMB acoustic angular scale (see for example~\cite{Niedermann:2023ssr,Poulin:2023lkg}). For the benchmark cosmology adopted above, our analytic estimates give $f_\star\simeq0.1$ at $z_\star\simeq3000$ for $(\varphi_i,\kappa_0)\simeq(0.77,1.24)$ in the fermionic case and $(0.74,1.00)$ in the bosonic case. To be specific, these values would lead to a percent-level reduction of the primordial sound horizon, which would require a similarly strong increase in $H_0$ to preserve its angular CMB scale. Combining the definition of $\kappa_0$ in Eq.~\eqref{eq:def_mu0} with the radiative-stability bounds in Eq.~\eqref{eq:bounds_y} yields (in both cases)
\begin{equation}
m_\chi\lesssim 5 \times10^{-3}\,\mathrm{eV}\,\kappa_0^{1/4}\,.
\end{equation}
For $\kappa_0=\mathcal{O}(1)$, the fermionic bound is incompatible with the Tremaine--Gunn bound $m_\chi\gtrsim\mathrm{keV}$ for fermions constituting all of dark matter. The bosonic scenario, in contrast, can satisfy radiative stability over a broad range of sub-eV masses, including the ultralight regime potentially probed by structure formation.\footnote{We also checked that higher-order terms in the bosonic one-loop potential of \eqref{eq:Veff_deformed_CW} preserve the flatness of the potential over the field range relevant for thawing. From \eqref{eq:scalar_CW_expansion}, the leading correction is $\Delta V_6 = y^3\phi^6/(192\pi^2 m_\chi^2)$. Comparing its derivative with $H_0^2\phi$, we obtain
\begin{align}\nonumber
  \frac{|\partial_\phi \Delta V_6|}{H_0^2|\phi|}
  = \frac{|y|m_\chi^2}{16\pi^2 H_0^2}
    \frac{\varphi^4}{2\kappa_0^2}
  \lesssim \frac{\varphi^4}{2\kappa_0^2} \ll 1\,,
\end{align}
where we used the radiative-stability bound \eqref{eq:bounds_y} and the late-time condition $\varphi^2/\kappa_0 \ll 1$. Each successive term carries an additional power of $\varphi^2/\kappa_0$.}
Thus, within this framework, a sizeable ``energy injection'' near equality favors light bosonic dark matter, without requiring its mass to lie close to current observational limits. 

This discussion is generalized in Fig.~\ref{fig:fz_from_phim0}, which shows $f_{\star}$ and $z_{\star}$ as a function of $\kappa_0$ and $\varphi_i$, using (\ref{eq_fz_fermions}) and (\ref{eq_fz_bosons}), for the same benchmark cosmology. The shaded region corresponds to $z_\star<0$, i.e., it describes the case when the scalar field never oscillates in the quadratic potential. The main observation from this is that there is a finite parameter range with sub-Planckian initial field values and $\kappa_0 = \mathcal{O}(1)$ for which our model predicts an early-dark-energy type behavior with $f_\star \lesssim 0.15$ around equality (corresponding roughly to the blue contour).
Of course, establishing whether this mechanism resolves the Hubble tension  requires a dedicated analysis of cosmological perturbations and a joint fit to CMB, BAO, and late-time data.

\subsubsection{Late-time quintessence}\label{sec:late}

Next, we consider the late-time dynamics of our model. As the universe expands, the $\chi$-dependent contribution to the effective potential gradually redshifts away, until the CW potential eventually dominates. We distinguish two qualitatively different regimes.

For sufficiently weak dark matter coupling corresponding to the shaded region of Fig.~\ref{fig:fz_from_phim0}, the field never enters an oscillatory regime and remains approximately frozen at its initial value $\phi_i$ due to Hubble friction. While the dark-matter-induced contribution to $\Omega_{\rm CWDE}$ initially redshifts like matter, the constant CW vacuum energy eventually takes over, and the model approaches ordinary hilltop quintessence. The onset of thawing is determined by Eq.~\eqref{eq:onset_of_oscillations}, with $U(\phi,a)\simeq V_{\rm eff}(\phi)$.  For a CW potential (in the regime where $\mu_{\rm eff} \ll H_0$), this gives
\begin{equation}\label{eq:thawing}
H^2 \sim
B\phi_i^2 \left|\ln\left(\frac{\phi_i^2}{v^2}\right)\right|
\quad \text{for}\qquad \phi_i\ll v\,.
\end{equation}

Thus, the onset of thawing is increasingly delayed as the initial field value approaches the hilltop. We note that a similar discussion would apply to a quartic hilltop. This is in contrast with a \textit{quadratic} hilltop potential, $V=V_0-\frac12m^2\phi^2$, whose curvature is fixed and for which thawing generically occurs when $H\sim m$.

The flattening of the CW potential near the origin has an important consequence. Combining Eq.~\eqref{eq:thawing} with the requirement that the CW vacuum energy accounts
for the observed dark energy density gives
\begin{equation}
B\, v^4 \sim \frac{H_0^2v^4}{\phi_i^2 \left|\ln(\phi_i^2/v^2)\right|}
\sim H_0^2M_{\rm Pl}^2,
\end{equation}
and hence
\begin{equation}
\phi_i\sim \frac{v^2}{M_{\rm Pl}} \left|\ln\left(\frac{\phi_i^2}{v^2}\right)\right|^{-1/2} \sim \frac{v^2}{M_{\rm Pl}}.
\label{eq:quint_est}
\end{equation}
Consequently, the CW scenario can realize quintessence with \textit{sub}-Planckian initial field values and symmetry-breaking scales. This differs from conventional axion hilltop quintessence,  $V(\phi)= m^2f^2[1+\cos(\phi/f)]\simeq V_0-\frac12m^2\phi^2$, which generically requires $f\gtrsim M_{\rm Pl}$ unless the initial field value is tuned exponentially close to the hilltop with $|\phi_i|/f \lesssim (M_\mathrm{Pl}/f) \exp{\left(- \mathcal{O}(1)M_\mathrm{Pl}/f\right)}$ (for $f \ll M_\mathrm{Pl}$)~\cite{Shlivko:2023wkx}.\footnote{Going away from the axion hilltop scenario does not help either. For a positive quadratic potential, $V(\phi)=\frac12 m^2\phi^2$, requiring both slow roll and the observed dark energy density leads to super-Planckian field values, potentially raising concerns about gravitational backreaction. To be specific, sufficient slow roll demands masses with $m\lesssim H_0$ which in turn necessitates initial field values $\phi_i \gtrsim \mathcal{O}(10) M_\mathrm{Pl}$ for the field's energy to account for all of dark energy (see~\cite{DAmico:2026fuy} for a recent discussion). However, flatter potentials $V(\phi)\propto\phi^p$ with $p<1$ have been proposed as an alternative~\cite{Dong:2010in,McAllister:2014mpa,DAmico:2017cda,DAmico:2018mnx}.
}

Albeit milder compared to the axion case, CW quintessence at first sight faces a similar initial-condition problem: the field must be placed sufficiently close to the maximum of its potential with $\phi_i \ll v$. Here our model provides a possible dynamical explanation. For sufficiently strong dark matter coupling corresponding to the colored region in Fig.~\ref{fig:fz_from_phim0}, the field undergoes oscillations about $\phi=0$ in the early universe. As discussed before, the oscillation amplitude decays approximately as $a^{-3/4}$ in the adiabatic regime. The field is therefore dynamically driven towards the origin. When the dark-matter-induced curvature eventually becomes subdominant, the CW potential takes over, releasing the field close to its hilltop. Thus, the same dark-sector interaction responsible for the early-time energy injection can also prepare the initial conditions for late-time quintessence!

\begin{figure}[!t]
	\centering
    \includegraphics[width=0.52\textwidth]{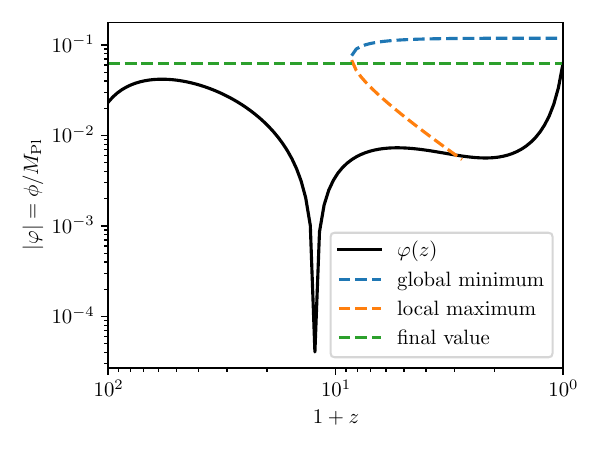}
	\caption{Late-time evolution in the CWDE model starting at $1+z_\mathrm{late}=100$. The damped oscillations around the $\chi$-induced minimum at $\phi=0$ overshoot the potential barrier (intersect with orange dashed line). Subsequently, the field  slow-rolls towards the minimum of the CW potential (blue dashed). This last stage gives rise to the model's quintessence behavior. We adopt the best fit parameters of the reduced fermionic run (see Tab.~\ref{tab:phase}).}
 \label{fig:example_detail}
\end{figure}

In the oscillatory phase, the $\chi$-induced mass scales as $m_{\phi}^2 \propto a^{-3}$, and the amplitude of oscillations decreases as $\bar{\phi} \propto a^{-3/4}$. In other words, the slope of the CW potential at that field value decreases more slowly and eventually the field will inevitably cross the barrier, $\partial_\phi U(\phi,a)=0$. This is illustrated in Fig.~\ref{fig:example_detail} as the intersection of the black and the dashed orange line.

The above scaling behavior implies that the initial field amplitude of order $M_{\rm Pl}$ (or slightly below) would be diluted today by a factor of order of $10^3$ provided the field starts oscillating around $z_{\star}\sim 3000$. Hence, we expect typical field values $\phi \lesssim 10^{-3} M_{\rm Pl}$ characterizing the hilltop initial conditions. Inserting this value into Eq.~(\ref{eq:quint_est}) for an uncoupled quintessence model, one finds that this roughly corresponds to  $v\sim 0.08 M_{\rm Pl}$, a sub-Planckian value. The same scaling law also implies that the energy density in the stiff component would contribute approximately a $10^{-6}$ fraction of the total matter energy density today, or $10^{-7}$ of the total energy. As a consequence, the late time dynamics will be dominated by vacuum energy of the CW hilltop. 
The remaining evolution follows the standard quintessence playbook. The field rolls towards the global minimum, albeit not reaching it by today. 

As the field rolls away from the origin, it mediates an attractive long-range force between dark matter particles. Its strength relative to gravity is $F_\phi/F_{\rm N}=2\beta_\chi^2$, where $\beta_\chi(\phi)\equiv M_{\rm Pl}M_\chi'(\phi)/M_\chi(\phi)$. So-called galactic warps, caused by the relative displacement between halo and stellar disk centers, place the conservative 95\% bound\footnote{The quoted bound accounts only for the static force. However, a rolling field also induces a velocity-dependent acceleration of dark matter~\cite{Desmond:2026lds}. We leave a quantitative assessment of this additional contribution in CWDE to future work.}
\begin{equation}
    |\beta_\chi(\phi_0)| < 0.029
    \label{eq:warp_bound}
\end{equation}
on the present-day coupling~\cite{Desmond:2026lds} (see Appendix~B therein for a derivation of $\beta_\chi$).
In the next section, we will constrain this late-time phase. In particular, we will investigate in a more quantitative way whether a viable late-time evolution remains compatible with a sizeable transient energy contribution at early times while satisfying the ``fifth force'' constraint in \eqref{eq:warp_bound}.

\section{Phenomenology}\label{sec:pheno}

\begin{figure}[!t]
    \centering
    \includegraphics[width=0.75\linewidth]{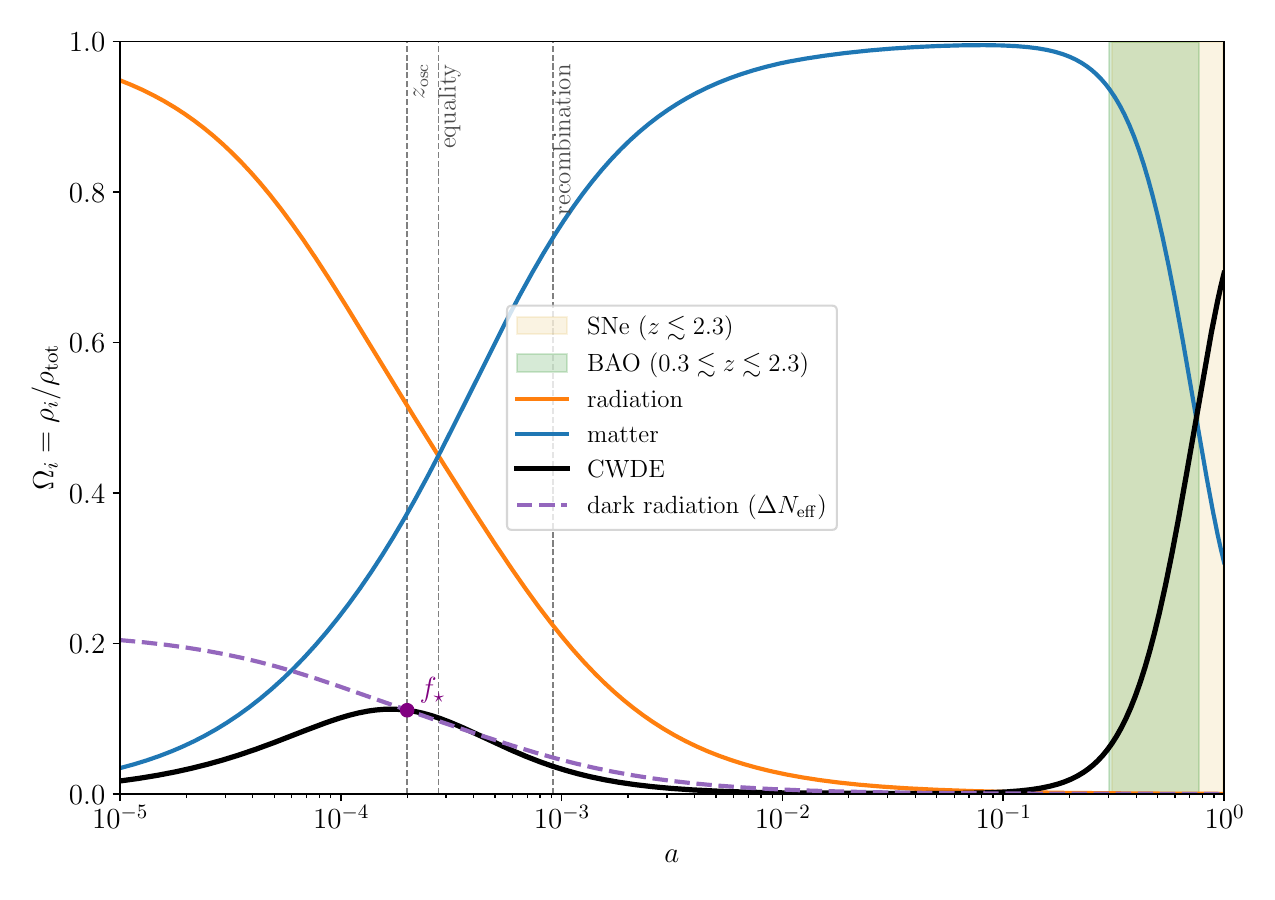}
    \caption{\footnotesize Schematic illustration of the energy budget in the CWDE model. The black line corresponds to the new dark energy component $\Omega_\mathrm{CWDE}(z)/E^2(z)$ (defined in \eqref{eq:Omega_CWDE}). As its crucial features, it leads to a localized energy injection before equality as a consequence of its coupling to dark matter, and at late times it provides evolving dark energy when the field rolls down its vacuum potential. For comparison, the purple dashed line shows a dark radiation contribution, which in contrast cannot provide a localized early-universe contribution. The green (+yellow) band indicates the sensitivity range of BAO (+SNe) data, which is used in this work to constrain the model.}
    \label{fig:schematic}
\end{figure}

Fig.~\ref{fig:schematic} illustrates the two epochs that characterize the background evolution of CWDE (black line). As discussed in Sec.~\ref{sec:early}, before matter--radiation equality, the coupling between the scalar field $\phi$ and dark matter gives rise to a transient contribution to the total energy density, corresponding to oscillations of $\phi$ around its minimum. During this epoch the field is damped towards the minimum of its potential at $\phi=0$. As discussed in Sec.~\ref{sec:late}, at late times, the field thaws and begins to roll down the CW
potential generated by radiative symmetry breaking. Here, we will use BAO and SNe data to constrain this late-time evolution (colored bands) and ask whether the allowed parameter range also permits a sizeable energy injection before equality. For comparison, the figure shows how the early-time contribution from dark radiation evolves over the same period, leading in contrast to CWDE to a more continuous energy contribution before equality.

\subsection{Methodology}
\label{sec:methodology}

We confront our model with late-time cosmological datasets. We include the most recent constraints from uncalibrated SNe by Pantheon+~\cite{Brout:2022vxf} and BAO by DESI DR2~\cite{DESI:2025zgx}. 
We obtain $E(z)$ by solving the coupled Klein–Gordon and Friedmann equations numerically. From it we compute the transverse comoving, Hubble, and volume-averaged distances,
\begin{equation}
  D_M(z) = \frac{c}{H_0} \int_0^z\frac{dz'}{E(z')},\quad
  D_H(z) = \frac{c}{H_0\,E(z)},\quad
  D_V(z) = \big[z\,D_M^2(z) D_H(z)\big]^{1/3},
\end{equation}
as well as the luminosity distance $D_L(z) = (1+z)\,D_M(z)$.
For Pantheon+ we analytically marginalize over the SN magnitude intercept. For DESI DR2 we use the measured distance ratios $D_M/r_d$, $D_H/r_d$, and $D_V/r_d$, treating $h r_d$ as a free nuisance parameter. Since the late-time datasets used here only constrain $E(z)$ at small redshifts, we do not model the physics around recombination that would determine $r_d$. Such an analysis, adding CMB information, is left for future work.

Posteriors are explored using the Markov chain Monte-Carlo (MCMC) sampler \textsc{emcee}~\cite{emcee}. The condition for convergence is that the length of the chain exceeds $50 \tau$ for every sampled parameter, where $\tau$ is the integrated autocorrelation time, which in turn is required to be stable to $2\%$ between subsequent checks. The best-fit points are found by performing a Nelder-Mead minimization~\cite{nelder1965simplex} of $\chi^2 = -2\ln \mathcal{L}$ from the sample with the highest posterior in the chain. Burn-in (first $3\tau$) is removed and thinning (every $\tau/2$-th step) is performed.

At any redshift, the total matter contribution to $E^2(z)$, combining baryons and $\chi$ dark matter, including the second term in (\ref{eq:Omega_CWDE}), is
\begin{equation}
\label{eq_Ezmatter}
   (1+z)^3\Bigl[ \Omega_b + \Omega_{\rm cdm}\frac{M_{\chi}(\phi)}{m_{\chi}}\Bigr]  = (1+z)^3\Bigl[ \Omega_b + \Omega_{\rm cdm}\Bigl(1+\frac{1}{2p} \frac{\varphi^2}{\kappa_0}\Bigr)^{p}\Bigr ] \, ,
\end{equation}
where we recall from \eqref{eq:Omega_cdm} and \eqref{eq_define_Omegam} that $\Omega_m=\Omega_b+\Omega_{\rm cdm}M_\chi(\phi_0)/m_\chi$.
The term in the square brackets can be written as
\begin{equation}
\label{eq_substituton}
    \Omega_b + \Omega_{\rm cdm}\Bigl(1+ \frac{1}{2p} \frac{\varphi^2}{\kappa_0}\Bigr)^{p} = ( \Omega_b + \Omega_{\rm cdm} ) \Bigl(1+ \frac{1}{2p} \frac{\varphi^2}{\kappa}\Bigr)^{p} + \mathcal{O}\Bigl( (\varphi^2/\kappa)^2 \Bigr)\,,
\end{equation}
where we introduced a new parameter
\begin{equation}
    \kappa 
= \frac{\Omega_{\rm cdm}+\Omega_b}{\Omega_{\rm cdm}}\,\kappa_0 \, .
\end{equation}
{For fermionic dark matter this substitution is exact because $M_\chi-m_\chi$ is proportional to $\varphi^2$. For bosonic dark matter it holds to first order in $\varphi^2/\kappa$.}
Applying Eq.~\eqref{eq_substituton} to the matter term at redshift
$z$ and using Eq.~\eqref{eq_define_Omegam} gives
\begin{equation}
        (1+z)^3 \Omega_m \frac{(\kappa+\varphi^2/(2p))^p}{(\kappa + \varphi_0^2/(2p))^p}.
\end{equation}
At late times we neglect radiation and work with the rescaled parameters $\kappa$, $k$, and $V_0$. Using $Bv^4/2=H_0^2M_{\rm Pl}^2V_0$ and $B=3g^4/(64\pi^2)$, the dictionary between microscopic and rescaled quantities reads
\begin{equation}
\label{eq:dict}
\begin{aligned}
    \phi &= M_{\rm Pl}\varphi, &
    m_\chi^{1/p} &= yM_{\rm Pl}^{1/p}\,\kappa\,
        \frac{\Omega_{\rm cdm}}{\Omega_b+\Omega_{\rm cdm}}, \\[2pt]
    v &= M_{\rm Pl}\,k^{-1/4}, &
    g &= \left(\frac{128\pi^2}{3}\,kV_0\right)^{1/4}
        \left(\frac{H_0}{M_{\rm Pl}}\right)^{1/2}.
\end{aligned}
\end{equation}

Here $\varphi$ is the field in reduced Planck units. The parameter $\kappa$ compares the bare dark matter mass to the $\phi$-induced component, i.e.~for $\kappa \sim \varphi^2$ both contributions are of the same order. The parameter $k$ fixes the symmetry-breaking scale, where $k>1$ corresponds to $v<M_{\rm Pl}$.  $V_0/3$ is the hilltop height, $\Delta V = B v^4/2$, in units of today's critical density. We measure time in units of $H_0^{-1}$. 
The coupled background equations then become
\begin{subequations}
\begin{align}
    3E^2
    &= \frac12\dot\varphi^2
    + 2V_0\left[
        k\varphi^4\left(\ln(\sqrt{k}\varphi^2)-\frac12\right)
        +\frac12
    \right]
    + \frac{3\Omega_m}{a^3}
    \left(\frac{\kappa+\varphi^2/(2p)}
               {\kappa+\varphi_0^2/(2p)}\right)^p,
    \\
    0
    &= \ddot\varphi + 3E\dot\varphi
    + 8V_0 k\varphi^3\ln(\sqrt{k}\varphi^2)
    + \frac{3\Omega_m}{a^3}
    \frac{\varphi\left(\kappa+\varphi^2/(2p)\right)^{p-1}}
         {\left(\kappa+\varphi_0^2/(2p)\right)^p},
\end{align}
\end{subequations}
where $p=1$ for fermions and $p=1/2$ for bosons.
If $\varphi^2/\kappa_0\ll1$ throughout the redshift range of interest ($z\ \lesssim 100$), we therefore expect similar late-time dynamics for fermionic and bosonic dark matter.

In addition to $\Omega_m$ and the BAO nuisance parameter $h r_d$, we sample four quantities: $f_\star$, $z_\star$, $V_0$, and the phase $\theta$, as we explain below. These determine $\kappa$ and the field data $(\varphi_{\rm late},\, \dot\varphi_{\rm late})$ at $z_{\rm late}=99$, where we start the numerical integration.
Overall, our full model thus constitutes a four-parameter extension of $\Lambda$CDM. Later we will see that the late-time dynamics is essentially only controlled by two of them.

For each sampling point, to compute the likelihood, the evolution equations are integrated from $z_\mathrm{late}$ to today, subject to two shooting conditions that fix the two parameters $k$ and $\varphi_0$, which are not known in advance. 
First, the value of $k$ is conveniently determined via a bisection method, requiring that $\Omega_{m} + \Omega_{\rm CWDE} = 1$ holds to a set precision. Indeed, for a given choice of parameters, $k$ controls the field's energy today. Larger values of $k$ (smaller vev) decrease $\Omega_{\rm CWDE}$ as the field rolls down earlier, diluting its energy, while for small values of $k$ (larger vev), the field remains stuck longer maintaining nearly constant energy. If the shooting fails the sampling point is discarded.
Second, the equations of motion depend on the present field value $\varphi_0$ through the dark matter mass ratio. We therefore treat it self-consistently: starting from an initial guess, we solve the evolution equations, read off the field value at $z=0$, feed it back as the new $\varphi_0$, and iterate until the input and the resulting endpoint agree to $1\%$.
The two loops are nested: each trial value of $k$ requires its own $\varphi_0$ iteration.

Instead of sampling over the microphysical parameters directly, we sample the more transparent quantities $f_{\star}$ and $z_{\star}$. For each pair, we infer the microscopic parameters $\kappa_0$ and $\varphi_i$. In practice, this is achieved by inverting (\ref{eq_fz_fermions}) and (\ref{eq_fz_bosons}) for the same benchmark cosmology. Here $z_\star$ denotes the estimated onset of oscillations and $f_\star$ the fractional energy density at that time. We estimate the amplitude of the field at $z_{\rm late}$, denoted by $\bar{\varphi}(z_{\rm late})$, by applying the adiabatic scaling from $z_\star$ onward. Since $m_\phi\sim H$ at onset, this gives an approximate normalization for the late-time initial conditions.
For fermionic dark matter, these relations read
\begin{equation}
\varphi_i^2 = 6 f_\star \,,
\qquad
\bar \varphi^2(z_\mathrm{late}) = \varphi^2_i\Big(\frac{1+z_\mathrm{late}}{1+z_{\star}}\Big)^{3/2}\,,
\qquad
\kappa_0 = \frac{3\Omega_{\rm cdm}(1-f_\star)}
             {\Omega_{\rm cdm}+\Omega_b+\Omega_r (1+z_{\star})}\,.
\label{eq:forwardF}
\end{equation}
For bosonic dark matter, we obtain
\begin{equation}
    \begin{aligned}
        \varphi_i^2& = \frac{3f_{\star}[2\Omega_{\rm cdm}+f_{\star}(\Omega_b+\Omega_r (1+z_{\star})-\Omega_{\rm cdm})]}
                   {\Omega_{\rm cdm}+(\Omega_b+\Omega_r (1+z_{\star}))f_{\star}}\,, \\
        \bar \varphi^2&(z_\mathrm{late}) = \varphi_i^2 \left(\frac{1+z_\mathrm{late}}{1+z_{\star}}\right)^{3/2}
\sqrt{\frac{\Omega_{\rm cdm}(1-f_{\star})}{\Omega_{\rm cdm}+(\Omega_b+\Omega_r (1+z_{\star}))f_{\star}}}\,
 ,\\
        \kappa_0 &= \frac{3\,\Omega_{\rm cdm}^2(1-f_{\star})^2}
             {(\Omega_{\rm cdm}+\Omega_b+\Omega_r (1+z_{\star}))[\Omega_{\rm cdm}+(\Omega_b+\Omega_r (1+z_{\star}))f_{\star}]}\,.
    \end{aligned}    
    \label{eq:forwardB}
\end{equation}

The choice of $f_{\star}$ and $z_{\star}$ does not specify the initial conditions for $\dot \varphi$ and $\varphi$ and, instead, only fixes the amplitude of the field at that redshift. We thus write
\begin{equation}\label{eq:phase}
    \varphi(z_\mathrm{late}) = \bar \varphi(z_\mathrm{late}) \cos\theta, \qquad \dot \varphi(z_\mathrm{late}) = \bar  \varphi(z_\mathrm{late})  m_{\varphi} \sin\theta
\end{equation}
and sample $\theta$. Here $m_\varphi$ is the $\chi$-induced mass introduced in \eqref{eq:m_phi} expressed in units of $H_0$. Assuming that $\varphi_0^2/(2p\kappa)\ll1$, we can approximate $m_\varphi^2(z_{\rm late})\simeq 3\Omega_m(1+z_{\rm late})^3/\kappa$ for sufficiently small amplitude.
In a full evolution from the frozen radiation-era initial conditions, the phase would be predicted.
We leave such an improved analysis to future work.

We compare CWDE with two reference models: flat $\Lambda$CDM and the $w_0w_a$ parametrization~\cite{Chevallier:2000qy, Linder:2002et}.
In the latter case, the equation of state parameter of dark energy is allowed to vary linearly with the scale factor,
\begin{equation}
    w(a) = w_0 + w_a(1-a)\, .
\end{equation}
Integrating the continuity equation for this parametrization gives
\begin{equation}
    E^2(z) = \Omega_m(1+z)^3 + (1-\Omega_m)(1+z)^{3(1+w_0 +w_a)} e^{-3w_a z/(1+z)}\, ,
\end{equation}
where $\Lambda$CDM is recovered for $w_a=w_0+1=0$.
We first checked that both model fits reproduce the published DESI DR2 and Pantheon+ constraints. Then we performed several complementary MCMC runs.

First we sample over the range of interest for $f_{\star}$ and $z_{\star}$ corresponding to the blue frames in Fig.~\ref{fig:fz_from_phim0}. We use the following uniform priors: $\log_{10} f_{\star} \in [-2.0, -0.7]$, $\log_{10}z_{\star} \in [3.5, 4.0]$, and $V_0 \in [0,3]$. The phase in Eq.~\eqref{eq:phase} is sampled over the range $[-\pi/2, \pi/2]$ (note that $\theta \rightarrow \theta +\pi$ leaves the dynamics unchanged). The remaining priors for the $\Lambda$CDM parameters are: $\Omega_m \in [0.1, 0.7]$, and $r_d h\in [70, 140]\,\mathrm{Mpc}$. 
For comparison with the $(w_0,w_a)$ parametrization, we map each sampling point onto effective values of $w_0$ and $w_a$ that take into account the sensitivity range of DESI BAO data, following the prescription from~\cite{Bayat:2025xfr}.

  \begin{table}[!t]
\centering
\begin{tabular}{lcccc}
\hline
Parameter & reduced (F) & reduced (B) & full (F) & full (B) \\
\hline
  $V_0$ & $2.181\pm 0.087$ & $2.174\pm 0.085$ & $2.179\pm 0.085$ & $2.177\pm 0.085$ \\
        & $(2.183)$ & $(2.178)$ & $(2.182)$ & $(2.181)$ \\
  $\Omega_m$ & $0.3142\pm 0.0093$ & $0.3138\pm 0.0093$ & $0.3138\pm 0.0091$ & $0.3138\pm 0.0093$ \\
             & $(0.3123)$ & $(0.3113)$ & $(0.3135)$ & $(0.3157)$ \\
  $h\,r_d\,[\mathrm{Mpc}]$ & $99.3\pm 1.1$ & $99.4\pm 1.1$ & $99.3\pm 1.1$ & $99.3\pm 1.2$ \\
                           & $(99.43)$ & $(99.34)$ & $(99.41)$ & $(99.40)$ \\
  $\theta$ & unconstrained & unconstrained & unconstrained & unconstrained \\
  $\log_{10} f_{\star}$ & $-0.921$ (fixed) & $-0.921$ (fixed) & unconstrained & unconstrained \\
                &  &  & $(-1.182)$ & $(-0.992)$ \\
  $\log_{10} z_{\star}$ & $3.6$ (fixed) & $3.6$ (fixed) & unconstrained & unconstrained \\
                &  &  & $(3.522)$ & $(3.515)$ \\
\hline
  $\log_{10}k$ & $3.91\pm 0.45$ & $4.14^{+0.15}_{-0.054}$ & $4.31^{+0.57}_{-0.23}$ & $4.44^{+0.48}_{-0.17}$ \\
               & $(3.706)$ & $(4.203)$ & $(3.813)$ & $(3.877)$ \\
    $|\varphi_0|$ & $< 0.096$ & $< 0.083$ & $< 0.087$ & $< 0.08$ \\
                & $(0.077)$ & $(0.065)$ & $(0.074)$ & $(0.072)$ \\
  $w_0$ & $-0.9943\pm 0.0027$ & $-0.9946^{+0.0028}_{-0.0022}$ & $-0.9956\pm 0.0026$ & $-0.9952^{+0.0023}_{-0.0034}$ \\
        & $(-0.9931)$ & $(-0.9940)$ & $(-0.9945)$ & $(-0.9934)$ \\
  $w_a$ & $-0.027\pm 0.013$ & $-0.026^{+0.011}_{-0.014}$ & $-0.021\pm 0.012$ & $-0.024^{+0.017}_{-0.011}$ \\
        & $(-0.032)$ & $(-0.029)$ & $(-0.025)$ & $(-0.031)$ \\
\hline
  $\chi^2_{\rm min}$ & $1412.61$ & $1412.65$ & $1412.62$ & $1412.62$ \\
\hline
\end{tabular}
\caption{Marginalized constraints for the joint Pantheon$+$ and DESI DR2 dataset, including the posterior means, $68\%$ credible intervals and best fit values in parentheses. For parameters bounded from one side, we quote the $95\%$ limits. In the reduced runs $f_{\star}=0.12$ and $\log_{10}(z_{\star})={3.6}$. Best fits and $\chi^2_{\rm min}$ are from a Nelder-Mead minimization.}
\label{tab:phase}
\end{table}

\subsection{Results} 

Our results are summarized in Tab.~\ref{tab:phase}, which shows the posterior means and credible intervals for each model. Tab.~\ref{t:chi2} gives the best-fit $\chi^2$ values and the contributions from the two datasets.

\begin{figure}[!t]
    \centering
    \includegraphics[width=0.99\linewidth]{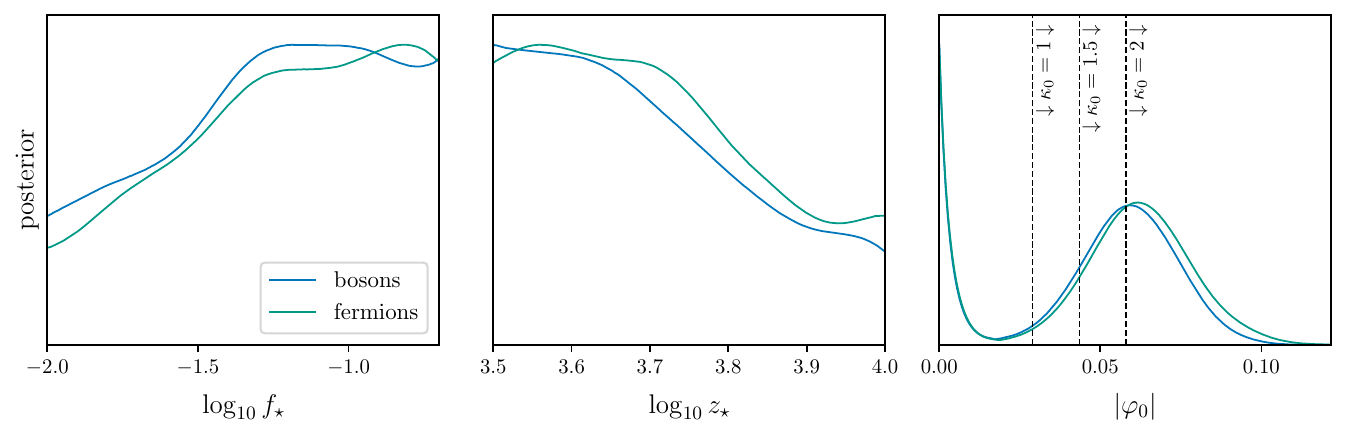}    
    \caption{One-dimensional marginalized posteriors from the full runs for the transient energy fraction $\log_{10}(f_{\star})$ (left), its redshift $\log_{10}(z_\star)$ (center), and the present-day field displacement $|\varphi_0|$ (right), for bosonic (blue) and fermionic (green) dark matter. The dashed vertical lines show the galactic-warp upper bounds from~\cite{Desmond:2026lds} for $\kappa_0=1$, $1.5$, and $2$. The bimodality in $|\varphi_0|$ reflects two scenarios: one where the scalar field remains frozen on the hilltop (left peak with $|\varphi_0| \to 0$) and another one where it behaves like a thawing quintessence field (right peak with $|\varphi_0| \simeq  0.06$). }
    \label{fig:1dposteriors}
\end{figure}

We find that the marginalized posteriors for $\log_{10} f_\star$ and $\log_{10} z_\star$ closely follow their flat priors, as shown in Fig.~\ref{fig:1dposteriors}. Thus, within the parameter range considered, the late-time data show little sensitivity to either the amplitude or the timing of the early-time energy injection. This is consistent with the rapid dilution of the oscillatory component: in the adiabatic quadratic regime its energy density redshifts as $a^{-9/2}$, so its contribution relative to matter falls as $a^{-3/2}$ (see also Fig.~\ref{fig:early_dynamics}). Even a sizeable transient around matter--radiation equality can therefore leave the field sufficiently close to the CW hilltop for thawing to occur only at very late times. This leads us to one of the main conclusions of this work: a late quintessence phase is compatible with a sizeable transient energy component at early times due to an effective decoupling between the late and early time dynamics. That way, CWDE addresses a common challenge for BiDE models highlighted in Ref.~\cite{Giare:2026tyk}.

Although our late-time analysis samples four additional quantities, the data mainly constrain $V_0$. The early-time parameters $f_\star$ and $z_\star$ remain weakly constrained over the range considered here (see Fig.~\ref{fig:1dposteriors}). Let us reiterate that they serve as proxies for the strength and timing of the transient energy contribution: we estimate them at the onset of oscillations and use cycle-averaged background quantities to connect to the late-time initial conditions at $z_\mathrm{late}$ where the numerical integration starts. We expect the broad range of strengths and timings admitted by this prescription to persist in a full numerical evolution starting from radiation domination, although testing this requires a dedicated analysis. Such an extended evolution would also fix the oscillation phase $\theta$, which we sample independently and find to be largely unconstrained, leaving effectively only $V_0$ as a physical parameter that can be meaningfully constrained by late-time data.

Motivated by this, we also performed reduced runs, where we fix $f_{\star}=0.12$ and $z_{\star}=3981$, corresponding to a sizeable transient contribution near matter–radiation equality. These values are a typical benchmark for early dark energy models addressing the Hubble tension~\cite{Karwal:2016vyq,Poulin:2018cxd,Poulin:2018dzj}.\footnote{Our matching prescription gives $\kappa=0.94$ and $\bar\varphi(z_{\rm late})=0.046$ for bosonic dark matter, and $\kappa=1.26$ and $\bar\varphi(z_{\rm late})=0.054$ for fermionic dark matter.} In these reduced runs, $V_0$ and $\theta$ are the only sampled CWDE parameters, while $k$ is fixed by the shooting condition. For both dark matter candidates, the best-fit $\chi^2$ differs from that of the corresponding full run by less than $0.1$, and the posterior means and credible intervals for the remaining parameters are almost unchanged. Moreover, as expected from the small-field expansion $\varphi^2/(2p\kappa_0)\ll1$, bosonic and fermionic dark matter give nearly identical late-time dynamics. To be specific, the runs give 95\% upper limits on the present-day field displacement of $|\varphi_0|<0.096$ (F) and $|\varphi_0|<0.083$ (B).
The $1$D posteriors for $\varphi_0$ are also shown in the right panel of Fig.~\ref{fig:1dposteriors} (for the full run, although the reduced runs lead to very similar results), where one can observe both the quintessence branch and the $\Lambda$CDM-like hilltop branch at small field values. 

Computing $\beta_\chi(\phi_0)\simeq\varphi_0/\kappa_0$ for both models, the galactic-warp bound in Eq.~\eqref{eq:warp_bound} gives $|\varphi_0|\lesssim 0.029\,\kappa_0$.
This bound is shown in the right panel of Fig.~\ref{fig:1dposteriors} for several values of $\kappa_0$, where we used the observation that the $|\varphi_0|$ posterior is insensitive to $\kappa_0$. The warp bound from Eq.~\eqref{eq:warp_bound} is satisfied to the left of each line for the corresponding value of $\kappa_0$.
Remarkably, for the values of $\kappa_0$ in the reduced runs, this is a tighter constraint than BAO and SNe alone. At fixed $f_\star$, a later onset of oscillations corresponds to a larger $\kappa_0$ [see Eqs.~\eqref{eq_fz_fermions} and~\eqref{eq_fz_bosons} as well as Fig.~\ref{fig:fz_from_phim0}] and hence permits a larger present-day field displacement. A joint analysis of late-time distances and dark matter fifth-force bounds (such as bounds inferred from galactic warps~\cite{Desmond:2026lds}) could therefore help constrain the timing of the early transient energy contribution, but does not by itself rule out the interesting part of parameter space for late-time evolving dark energy.

Translating the results of the reduced runs into microscopic parameters using Eq.~\eqref{eq:dict}, we find that the symmetry-breaking scale is near-Planckian, $v\sim 0.1\, M_{\rm Pl}$. Together with the inferred height of the CW potential, this points to a tiny gauge coupling of order $g\sim 10^{-28}$. The early-time matching also fixes the portal coupling once the dark matter mass is specified: for the reduced runs we obtain $y \simeq 0.95\,m_\chi/M_{\rm Pl}$ for fermions and $y \simeq 1.27\,(m_\chi/M_{\rm Pl})^2$ for bosons. However, as discussed before, in the fermionic case due to a tighter lower bound on the allowed dark matter mass, the coupling induces a radiative correction to the quintessence mass that must be tuned away in the low-energy EFT. 

\begin{table}[!t]
  \centering
  \begin{tabular}{lrrrr}
    \hline
    model & $\chi^2_{\rm SN}$ & $\chi^2_{\rm BAO}$ & $\chi^2$ & $\Delta\chi^2$ \\
    \hline
    $\Lambda$CDM   & 1405.3 & 10.9 & 1416.1 & --- \\
    $w_0w_a$CDM    & 1402.6 & 8.7  & 1411.3 & $-4.9$ \\
    CWDE  (F)         & 1402.4 & 10.2 & 1412.6 & $ -3.5$ \\
    CWDE  (B)         & 1402.5 & 10.1 & 1412.6 & $ -3.5$ \\
    CWDE, reduced (F)         & 1402.5 & 10.1 & 1412.6 & $ -3.5$ \\
    CWDE, reduced  (B)         & 1402.5 & 10.2 & 1412.7 & $ -3.5$ \\
    \hline
  \end{tabular}
  \caption{Best-fit $\chi^2$ for the joint Pantheon$+$ and DESI DR2 analysis. CWDE in its different incarnations leads to a similar fit improvement as $w_0w_a$CDM when tested against these data sets.}
  \label{t:chi2}
\end{table}

For DESI DR2 BAO and Pantheon+, we find that CWDE improves the best-fit $\chi^2$ by $3.5$ units relative to $\Lambda$CDM, compared with $4.9$ for $w_0w_a$CDM. The two models thus give comparably weak improvements for the late-time data considered here. In fact, for $w_0w_a$CDM, DESI quotes only a very mild preference of $1.7\sigma$ over $\Lambda$CDM for this data combination (although the evidence is higher for other SNe datasets not analysed in this work, such as Union3 or DESY5). 

At this point, it is instructive to elaborate more on $w_0w_a$CDM: The model's evidence rises to $2.8\sigma$ when CMB data are included. In this combined fit the preferred evolution crosses the phantom divide~\cite{DESI:2025zgx}. Part of the gain in significance can be attributed to the mild $2.3\sigma$ discrepancy between the parameters inferred from CMB and DESI BAO data within $\Lambda$CDM, which is relieved through the model's phantom regime. As was pointed out in the literature~\cite{Chaussidon:2025npr,Jhaveri:2026bla,Schoneberg:2026buf}, this leaves open an ``early-time loophole'': a transient energy contribution before recombination can change the CMB calibration of the sound horizon and ease this CMB--BAO tension, allowing late-time thawing quintessence to fit the combined data \textit{without} a phantom field. As we will argue further below, our model exploits this ``early-time loophole'' by connecting a (non-phantom) quintessence phase with an early-universe energy injection.

\begin{figure}[!t]
    \centering
    \includegraphics[width=0.5\linewidth]{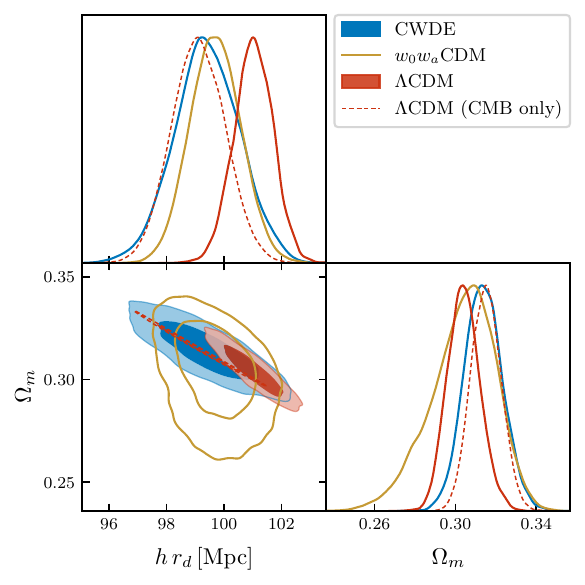}
    \caption{Marginalized $68\%$ and $95\%$ credible regions in the $(h\,r_d,\Omega_m)$ plane. Solid contours show the DESI DR2 BAO and Pantheon+ constraints for bosonic CWDE (blue), $\Lambda$CDM (red), and $w_0w_a$CDM (orange). The fermionic CWDE contours are nearly identical to the bosonic ones and are omitted for clarity. Dashed red contours show the Planck 2018 CMB-only constraints for $\Lambda$CDM. In the late-time fits $h\,r_d$ is sampled freely, whereas in the Planck fit it is a derived quantity.}
    \label{fig:om_rdh}
\end{figure}

Fig.~\ref{fig:om_rdh} shows the marginalized constraints in the $(h\,r_d,\Omega_m)$ plane. The solid contours are obtained from DESI DR2 BAO and Pantheon+, while the dashed red contours show the Planck 2018 CMB-only constraints assuming $\Lambda$CDM. The slight offset between the two red contours reflects the CMB--BAO tension discussed above, which remains visible after including Pantheon+. Relative to $\Lambda$CDM, the late-time CWDE posterior extends to larger $\Omega_m$ and overlaps more broadly with the Planck reference contour. A similar broadening occurs for $w_0w_a$CDM.

The dashed contour is, of course, specific to $\Lambda$CDM, while both $w_0w_a$CDM and CWDE can change the CMB-inferred constraints through the late-time expansion history. However, only CWDE can also change the sound horizon itself. 
To see why this matters, consider first uncoupled thawing quintessence. At fixed $H_0$ and present matter density, its dark energy density is higher in the recent past than for a cosmological constant. This raises $H(z)$ and shortens the comoving distance to last scattering, $D_M(z_{\rm rec})$, while leaving the sound horizon $r_s(z_{\rm rec})$ essentially unchanged. Since the CMB tightly constrains $\theta_\star=r_s(z_{\rm rec})/D_M(z_{\rm rec})$, the other cosmological parameters must shift to compensate. For uncoupled quintessence, these shifts can exacerbate the CMB--BAO discrepancy even when the fit to SNe improves~\cite{Shlivko:2026jxa}.

Now, the CWDE model allows two different types of compensation, which are absent for uncoupled quintessence. First, its coupling to dark matter modifies the late-time expansion and can, in principle, give rise to an \textit{effective} phantom equation of state even though the scalar field is microscopically healthy~\cite{Das:2005yj,Khoury:2025txd}. More importantly here, the early transient energy raises the expansion rate before recombination and thereby reduces $r_s(z_{\rm rec})$. If the sound horizon and the distance to last scattering decrease by comparable fractions, the CMB acoustic angle is preserved. The same transient also reduces the drag horizon $r_d$ that calibrates the BAO distances. This possibility is illustrated by Ref.~\cite{Jhaveri:2026bla}, where early dark energy combined with thawing quintessence improves the joint CMB, BAO and SN fit by nearly as much as $w_0w_a$CDM, without requiring a phantom field (for a broader discussion of the dependence on early cosmology, see also Ref.~\cite{Schoneberg:2026buf}). In CWDE, the early transient and late-time thawing arise from the same scalar field.  Our model can thus be viewed as a possible realization of this early and late modification scenario. In this work, we provided a first sanity check of this idea, by demonstrating that a late quintessence phase does not hamper the model's ability to provide a sizeable transient energy around equality.

\section{Conclusion}
We have shown that the modulus of a complex scalar charged under a dark $\mathrm{U}(1)$ can give rise to two distinct epochs of dark energy. Radiative symmetry breaking generates the CW potential on which the field thaws at late times, while a weak coupling to dark matter allows the same field to contribute to the expansion rate around matter–radiation equality and deviate from canonical quintessence at late times.

These two epochs are linked to each other through a phase of rapid dilution, where the scalar oscillates around the minimum of a dark-matter-induced quadratic potential and its energy density scales approximately as $a^{-9/2}$. A sizeable contribution near equality can therefore still leave the field close enough to the flat CW hilltop to drive the accelerated expansion today.

Requiring the quintessence potential to remain radiatively stable favors light bosonic dark matter when the early contribution is sizeable. In fact, we have shown that for bosonic dark matter with masses well below $10^{-3}\rm eV$, a small bare mass term $\mu$ for $\phi$ is stable against radiative corrections involving the dark matter field.
Compared to related axion scenarios, the CWDE model provides a milder sensitivity for the thawing dynamics to the initial conditions. Simply speaking, the field need not be tuned as close to the hilltop for thawing to arise at the right moment. Furthermore, our scenario offers a possible dynamical explanation for the near-hilltop field value at late times due to its coupling to dark matter.

We also performed a first fit against late-time cosmological data using an adiabatic approximation to match the early oscillatory phase to the late-time evolution. For DESI DR2 BAO and Pantheon+, CWDE improves the best-fit $\chi^2$ by $3.5$ units relative to $\Lambda$CDM, compared with $4.9$ for the $w_0w_a$ parametrization. Fixing the early-time parameters to $f_\star=0.12$ and $z_\star\simeq4000$ changes the best-fit $\chi^2$ by less than $0.1$. The late-time data thus accommodate an early transient energy contribution while placing little constraint on its amplitude or timing over the range explored. This makes the model an interesting BiDE candidate with future applications to the Hubble tension.

The early transient contribution and late-time thawing act on two ends of the cosmological distance ratio that determines the angular scale $\theta_{\star}$ of the CMB peaks: the former shortens the primordial sound horizon $r_s(z_{\rm rec})$, while the latter can shorten the comoving distance to last scattering, $D_M(z_{\rm rec})$. If the two distances decrease by similar fractions, their ratio, $\theta_\star=r_s(z_{\rm rec})/D_M(z_{\rm rec})$, is preserved. In CWDE, both effects arise from the dynamics of a single scalar field, providing a microscopic realization of the hybrid early- and late-dark-energy scenario explored in Ref.~\cite{Jhaveri:2026bla}.

The decisive test, which is left for future work, is whether the same field evolution that fits the late-time distances can reduce the sound horizon sufficiently while reproducing the CMB acoustic peaks and damping tail. This requires going beyond the cycle-average approximation employed here and  evolving the coupled perturbations and fitting the CMB data jointly with BAO and SNe. Such an analysis would also test whether the CMB can distinguish the slower onset of the CWDE energy injection from the sharper injections in ETOS approaches such as axion-like early dark energy and cold NEDE, or from the more continuous effects of dark radiation and dark-matter drag in the SIDR and DRMD realizations of hot NEDE. 

Finally, the same dark matter coupling that sets the timing $z_\star$ of the early energy injection also mediates a fifth force today. Crucially, this force only acts on dark matter and is unique to the BiDE approaches that rely on a coupling between quintessence and dark matter. Combining late-time distance measurements with fifth-force bounds, such as the ones arising from galactic warps~\cite{Desmond:2026lds}, could therefore help constrain the redshift $z_\star$ of the injection and discriminate this scenario from ETOS models without a fifth force.

\section*{Acknowledgements}
The work of AC was supported by the Swedish Research Council (VR) under grants 2018-03641 and 2019-02337. FN was supported by VR Starting Grant 2022-03160 of the Swedish Research Council.  MSS acknowledges Nordita and CERN for their kind hospitality through their respective Corresponding Fellow and Visiting Scientist programs.  AI was used in the workflow when implementing the numerics and cross-checking selected calculations.

\appendix

\section{One-loop corrections}\label{app:one_loop_potential}

In this appendix, we derive the effective potential used in Eq.~\eqref{eq:Veff_deformed_CW}. For the radial background field $\phi\equiv\sqrt{2}|\Phi|$, the one-loop contributions to the effective potential in the $\overline{\mathrm{MS}}$ scheme can be decomposed into two terms $V_1 = \Delta V_A(\phi) + \Delta V_\chi(\phi)$~\cite{Martin:2001vx} (neglecting contributions from scalar self-interactions). The first term is the gauge boson contribution
\begin{align}
      \Delta V_A(\phi)
    =
    \frac{3m_A^4(\phi)}{64\pi^2}
    \left(
        \ln\frac{m_A^2(\phi)}{Q^2}
        -\frac{5}{6}
    \right)\,,
\end{align}
where the field-dependent gauge-boson mass is $ m_A^2(\phi)=g^2\phi^2$ and $Q$ denotes the renormalization scale.
For fermionic dark matter, the second term is
\begin{align}
      \Delta V_\chi(\phi)
    =
    -\frac{M_\chi^4(\phi)}{16\pi^2}
    \left(
        \ln\frac{M_\chi^2(\phi)}{Q^2}
        -\frac{3}{2}
    \right)\,,
\end{align}
where the field-dependent mass is $M_\chi(\phi)=m_\chi+\frac{y}{2M_{\rm Pl}}\phi^2$. Omitting field-independent terms and expanding for
$|y\phi^2/(2M_{\rm Pl}m_\chi)|\ll1$, the fermionic term becomes
\begin{align}
    \Delta V_\chi(\phi)
    &=
    -\frac{y m_\chi^3}{8\pi^2M_{\rm Pl}}
    \left(
        \ln\frac{m_\chi^2}{Q^2}-1
    \right)\phi^2
    -\frac{y^2m_\chi^2}{32\pi^2M_{\rm Pl}^2}
    \left(
        3\ln\frac{m_\chi^2}{Q^2}-1
    \right)\phi^4
    +\mathcal{O}\left(
        \frac{y^3m_\chi\phi^6}
        {16\pi^2M_{\rm Pl}^3}
    \right).
    \label{eq:fermion_expansion}
\end{align}
Combining this with $V_\mathrm{cl}$ in \eqref{eq:vac_pot}, the first two terms can be absorbed into the effective scalar parameters
\begin{align}
    \mu_{\rm eff}^2
    &=
    \mu^2
    +\frac{y m_\chi^3}{4\pi^2M_{\rm Pl}}
    \left(
        \ln\frac{m_\chi^2}{Q^2}-1
    \right),
    \nonumber\\
    \lambda_{\rm eff}
    &=
    \lambda
    -\frac{y^2m_\chi^2}{8\pi^2M_{\rm Pl}^2}
    \left(
        3\ln\frac{m_\chi^2}{Q^2}-1
    \right)\,.
    \label{eq:effective_scalar_parameters}
\end{align}

For real scalar dark matter, the field-dependent mass is
$M_\chi^2(\phi)=m_\chi^2+y\phi^2$, and the dark-matter contribution to the one-loop potential is instead
\begin{align}
\Delta V_\chi(\phi)
=
\frac{M_\chi^4(\phi)}{64\pi^2}
\left(
\ln\frac{M_\chi^2(\phi)}{Q^2}
-\frac{3}{2}
\right).
\end{align}
Dropping a field-independent term and expanding for
$|y\phi^2/m_\chi^2|\ll1$ gives
\begin{align}
    \Delta V_\chi(\phi)
    &=
    \frac{y m_\chi^2}{32\pi^2}
    \left(
        \ln\frac{m_\chi^2}{Q^2}-1
    \right)\phi^2
    +\frac{y^2}{64\pi^2}
    \ln\frac{m_\chi^2}{Q^2}\,\phi^4
    +\mathcal{O}\left(
        \frac{y^3\phi^6}{192\pi^2m_\chi^2}
    \right).
    \label{eq:scalar_CW_expansion}
\end{align}
The quadratic and quartic terms can again be absorbed into the scalar parameters, yielding
\begin{align}
    \mu_{\rm eff}^2
    &=
    \mu^2
    -\frac{y m_\chi^2}{16\pi^2}
    \left(
        \ln\frac{m_\chi^2}{Q^2}-1
    \right),
    \nonumber\\
    \lambda_{\rm eff}
    &=
    \lambda
    +\frac{y^2}{16\pi^2}
    \ln\frac{m_\chi^2}{Q^2}.
    \label{eq:effective_parameters_bosonic}
\end{align}

In both cases, writing $B=3g^4/(64\pi^2)$ and neglecting the higher-order terms in the dark-matter expansion, the one-loop effective potential can be written as
\begin{align}
    V_{\rm eff}(\phi) = \tilde V_0 -\frac{\mu_{\rm eff}^2}{2}\phi^2
    +\frac{\lambda_{\rm eff}}{4}\phi^4 +B\phi^4
    \left( \ln\frac{g^2\phi^2}{Q^2}  -\frac{5}{6}  \right) + \mathcal{O}(\phi^6).
    \label{eq:Veff_Q}
\end{align}
The minimum condition at $\phi=v$ becomes
\begin{align}
    \mu_{\rm eff}^2
    =
    v^2
    \left[
        \lambda_{\rm eff}
        +4B
        \left(
            \ln\frac{g^2v^2}{Q^2}
            -\frac{1}{3}
        \right)
    \right].
    \label{eq:minimum_relation}
\end{align}
Eliminating $\lambda_{\rm eff}$ in favor of $v$ using Eq.~\eqref{eq:minimum_relation} removes the explicit dependence on $Q$. 
The potential can then be rearranged into Eq.~\eqref{eq:Veff_deformed_CW}, with the additive constant chosen such that $V_{\rm eff}(v)=0$.

\bibliography{ref}

\end{document}